\documentclass[%
 preprint, 
nofootinbib,
 amsmath,amssymb,
 aps, physrev,
]{revtex4-2}

\usepackage{graphicx}
\usepackage{dcolumn}
\usepackage{bm}

\usepackage{graphicx,multirow}
\usepackage{bm}
\usepackage{booktabs}
\usepackage{amsmath}
\usepackage{amssymb}
\usepackage{amscd}
\usepackage{latexsym}
\usepackage{slashed}
\usepackage{color}
\usepackage{graphicx}
\usepackage{ulem}
\usepackage{color}
\usepackage[caption=false]{subfig}
\usepackage{endnotes}

\def\ltap{\raisebox{-.6ex}{\rlap{$\,\sim\,$}} \raisebox{.4ex}{$\,<\,$}}

\usepackage{lineno}

\begin{document}

\title{High-precision DGLAP evolution 
and perturbative systematic uncertainties 
   using resummation-scale techniques}

\author{F.~Hautmann}
\affiliation{University of Oxford, Oxford OX1 3PU, United Kingdom}
\author{S.~Moch}
\affiliation{Universit{\" a}t Hamburg, Luruper Chaussee 149, D--22761 Hamburg, Germany}
\author{O.~Zenaiev}
\affiliation{Universit{\" a}t Hamburg, Luruper Chaussee 149, D--22761 Hamburg, Germany}

\begin{abstract}
\noindent
We investigate  theoretical systematic uncertainties  
from the truncation of the 
perturbative expansions of QCD evolution kernels 
in DGLAP equations for parton distributions.  
To this end, we employ techniques based on the 
use of resummation scales in 
renormalisation group equations. We present the 
application of the resummation-scale technique to evaluate 
DGLAP theoretical uncertainties  
from perturbative QCD contributions 
beyond three loops.   
We discuss currently available 
approximate results at four loops in this context. 
\end{abstract}

\maketitle


\section{Introduction}
\label{sec1}

The Dokshitzer-Gribov-Lipatov-Altarelli-Parisi (DGLAP) 
equations~\cite{Gribov:1972ri,Altarelli:1977zs,Dokshitzer:1977sg} 
control the evolution of parton distribution functions (PDFs) in Quantum 
Chromodynamics (QCD). They constitute an essential ingredient to 
obtain theoretical predictions for physical cross sections in 
hadronic collisions via 
QCD hard-scattering factorisation formulas~\cite{Collins:1989gx}.  
Perturbative QCD corrections to the DGLAP evolution kernels, 
the partonic splitting functions,  
are known at 
next-to-leading order (NLO)~\cite{Curci:1980uw,Furmanski:1980cm} 
and next-to-next-to-leading order (NNLO)~\cite{Moch:2004pa,Vogt:2004mw} 
in the coupling $\alpha_s$.  
In the context of the high-precision physics program at 
present and future high-energy colliders,  
 a great effort is being devoted to computing the 
next-to-next-to-next-to-leading-order 
(N3LO) corrections~\cite{Falcioni:2025hfz,Falcioni:2024qpd,Falcioni:2024xyt,Falcioni:2023tzp,Moch:2023tdj,Falcioni:2023vqq,Falcioni:2023luc,Moch:2026fdf,Kniehl:2026eij,Kniehl:2025ttz,Kniehl:2025jfs,Gehrmann:2026qbl,Gehrmann:2026dai,Gehrmann:2023iah,Gehrmann:2023cqm}. 
PDF sets based on the available, ``approximate N3LO'' (aN3LO) results 
have been obtained~\cite{McGowan:2022nag,Cridge:2023ryv,Cridge:2023ozx,NNPDF:2024nan,Guzzi:2026ktp} from global fits to collider data. Detailed comparisons  
of aN3LO DGLAP implementations have been 
carried out in Ref.~\cite{Cooper-Sarkar:2024crx}. 

 With the high accuracy reached by perturbative calculations, 
 reliable methods are needed to also estimate the theoretical 
 systematic uncertainties arising from yet unknown  perturbative higher orders. 
Several approaches are being investigated 
 to treat these uncertainties, see 
 e.g.~\cite{Cacciari:2011ze,Bagnaschi:2014wea,NNPDF:2019ubu,Harland-Lang:2018bxd,Ball:2021icz,NNPDF:2024dpb,Kassabov:2022orn,Duhr:2021mfd,Bonvini:2020xeo,Tackmann:2024kci,Ghosh:2022lrf,Lim:2024nsk,Rogers:2026qlt}. 
  Refs.~\cite{Bertone:2022sso,Bertone:2024snr}
 have recently proposed 
 a technique based on the use of   
 so-called resummation scales, and their variations.  
 This technique employs methods from  the QCD literature on 
 soft-gluon and transverse-momentum resummations  
 (see, e.g.,~\cite{Catani:2003zt,Bozzi:2005wk,Angeles-Martinez:2015sea,Camarda:2019zyx}).   It is  designed    
 to treat theoretical 
 uncertainties due to the perturbative 
 truncation of renormalisation group equations (RGEs), and is 
  applicable to the resummation of collinear logarithms embodied by 
the  DGLAP equations. 
 
 The purpose of this Letter is to apply 
 the resummation-scale technique 
 to DGLAP evolution equations in order 
 to evaluate theoretical systematic uncertainties 
  from perturbative QCD contributions beyond NNLO, i.e., at the level of 
 the QCD corrections which are currently being calculated. 
We will proceed as follows. We will first briefly review the 
resummation-scale technique in Sec.~\ref{sec2}. Then we will apply it 
to NNLO DGLAP equations in Sec.~\ref{sec3}, comparing the results 
with available aN3LO results~\cite{Cooper-Sarkar:2024crx} 
and discussing  their main features. We will conclude in Sec.~\ref{sec4}.

\section{Emergent resummation scales}
\label{sec2}

Let us recall the method of 
Refs.~\cite{Bertone:2022sso,Hautmann:2022nri}, dubbed 
``emergent resummation scales''. 
The method is formulated for RGEs of the general form 
\begin{equation}
  \label{eq:RGEproto}
  \frac{d}{d\ln \mu} \ln R (\mu)= \gamma(\alpha_s(\mu))\,,
\end{equation}
where $R$ is a renormalised quantity, $\mu$ is the renormalisation
scale, and $\gamma$ is the appropriate anomalous dimension, 
calculable in perturbation theory as a power series expansion in the
coupling $\alpha_s$. 
The perturbative expansion of  $\gamma$ truncated at order $p$ 
is 
\begin{equation}
  \label{eq:gamma-expand}
  \gamma(\alpha_s(\mu)) =
  \sum_{n=0}^p a_s^{n+1}(\mu)\gamma_{n}\,,
\end{equation}
with $a_s(\mu) \equiv \alpha_s(\mu)/(4\pi)$. 
The general form (\ref{eq:RGEproto}) is fulfilled by 
DGLAP evolution equations  as well as 
the evolution equation for the running coupling $\alpha_s$. 

At any finite order of truncation $p$,  solutions 
of Eq.~(\ref{eq:RGEproto}) are characterised by 
logarithmically-enhanced terms of 
the kind $L_1=a_s(\mu_0)\ln(\mu/\mu_0)$, potentially large    
when $\mu$ and $\mu_0$ are far apart, so that,  
despite the presence of $a_s(\mu_0)$,   powers of $L_1$ are to be 
summed to all orders in perturbation theory. 
As in QCD resummed calculations~\cite{Catani:2003zt,Bozzi:2005wk}, 
 we introduce the ``resummation scale''  $\kappa\mu$,  
where the parameter $\kappa$ is of order ${\cal O} (1)$, 
and decompose $L_1$  as 
\begin{equation}
  L_1=L_{\kappa}- a_s(\mu_0)\ln\kappa\,,\quad\mbox{with}\quad L_{\kappa}=a_s(\mu_0)\ln\left( \kappa \mu / \mu_0\right)\, . 
  \label{eq:SplitResScale}
\end{equation}

The term   $a_s(\mu_0)\ln\kappa$ in Eq.~(\ref{eq:SplitResScale}) is 
perturbatively small, so that  the RGE solution  may be expanded 
around $L_1=L_{\kappa}$, by summing powers of 
$L_{\kappa}$ while  retaining powers of 
$a_s(\mu_0)\ln\kappa$ only up to the nominal accuracy set by the 
truncation order. Variations of 
$\kappa$ in the vicinity of unity  give rise to subleading terms
which provide an estimate of the perturbative systematic 
uncertainty associated with the RGE.   Using the scaling variable 
$\lambda = \beta_0 L_\kappa$, where $\beta_0$ is the leading order 
coefficient of the QCD $\beta$ function, RGE 
solutions are expressed in Refs.~\cite{Bertone:2022sso,Bertone:2024snr} 
in terms of exponentials of series of the form 
$ \sum_{m=0}^{p}a_s^m(\mu)
  g_{m}(\lambda,\kappa)$. The functions $ g_{m}(\lambda,\kappa)$ 
  have  perturbatively-calculable expressions, which 
  are given explicitly  in Ref.~\cite{Bertone:2024snr} up to 
  next-to-next-to-leading-logarithmic accuracy for several examples. 

The above technique introduces the resummation scale 
at the level of the summed logarithms in the solution of the RGE. 
An alternative, but 
essentially equivalent technique introduces it at the level 
of the RGE by displacing the scale of the running 
coupling in the anomalous dimension~\cite{Bertone:2022sso}. 
To this end, consider the scale change in Eq.~(\ref{eq:RGEproto}) 
induced by the renormalisation group transformation $\mu \to \xi \mu$, 
$\alpha_s (\mu) \to \alpha_s (\xi \mu)$. Take for instance the order 
of truncation $p = 2$ in Eq.~(\ref{eq:gamma-expand}). Solving the 
evolution equation for the running coupling,  
\begin{equation}
\label{eq-for-as-second-order} 
  \frac{d}{d\ln \mu} \ln a_s (\mu) = 
    a_s(\mu)\beta_0+a_s^2 (\mu) \beta_1 + {\cal O} (\alpha_s^3) \,    ,  
\end{equation}
and using this solution to express $\gamma$ 
in Eq.~(\ref{eq:gamma-expand}) in terms of $a_s (\xi \mu)$, 
we obtain 
\begin{eqnarray}  
  \label{eq:andimscale}
  \gamma(\alpha_s(\mu), \xi) &=&
    a_s(\xi\mu)   \gamma_0   +a_s^2(\xi\mu)
                                          \left[\gamma_1 - \beta_0 \gamma_0 \ln\xi\right] 
    \nonumber\\                                  
    &+&
    a_s^3(\xi\mu)  \left[\gamma_2 - \left(\beta_1 \gamma_0 + 2 \beta_0 \gamma_1 \right)\ln\xi+ \beta_0^2 \gamma_0 \ln^2\xi    \right]   + 
{\cal O} (\alpha_s^4)\,. 
\end{eqnarray} 

  Variations
of $\xi$ around unity in Eq.~(\ref{eq:andimscale})  can be 
shown~\cite{Bertone:2024snr} to be in 
one-to-one correspondence with 
variations of $\kappa$ in Eq.~(\ref{eq:SplitResScale}) 
in the RGE solution.  The parameter $\xi$ can thus also be 
viewed as a resummation scale, with variations of $\xi$ 
providing an estimate of RGE systematic uncertainties. 

The method of resummation-scale variations is implemented in the 
numerical code 
{\tt APFEL++}~\cite{Bertone:2013vaa, Bertone:2017gds} 
for DGLAP evolution. Ref.~\cite{Abdolmaleki:2026}   
 applies this method to perform 
NNLO PDF fits to deep-inelastic scattering HERA data~\cite{H1:2015ubc} 
using the open-source platform 
 \texttt{xFitter}~\cite{xFitter:2022zjb,Alekhin:2014irh} and thus determine, for 
 the first time, the impact of RGE systematic uncertainties on PDF 
 extractions. 
 
 In the next section we present the application of 
  the method of 
 resummation-scale variations to study the 
 DGLAP perturbative systematics from QCD contributions 
 beyond three loops,  
  and compare the outcome with available  
  results at four loops, i.e., aN3LO results.

\section{DGLAP perturbative systematics at high loop order}
\label{sec3}

\begin{figure}
    \centering
    \includegraphics[width=1.0\linewidth]{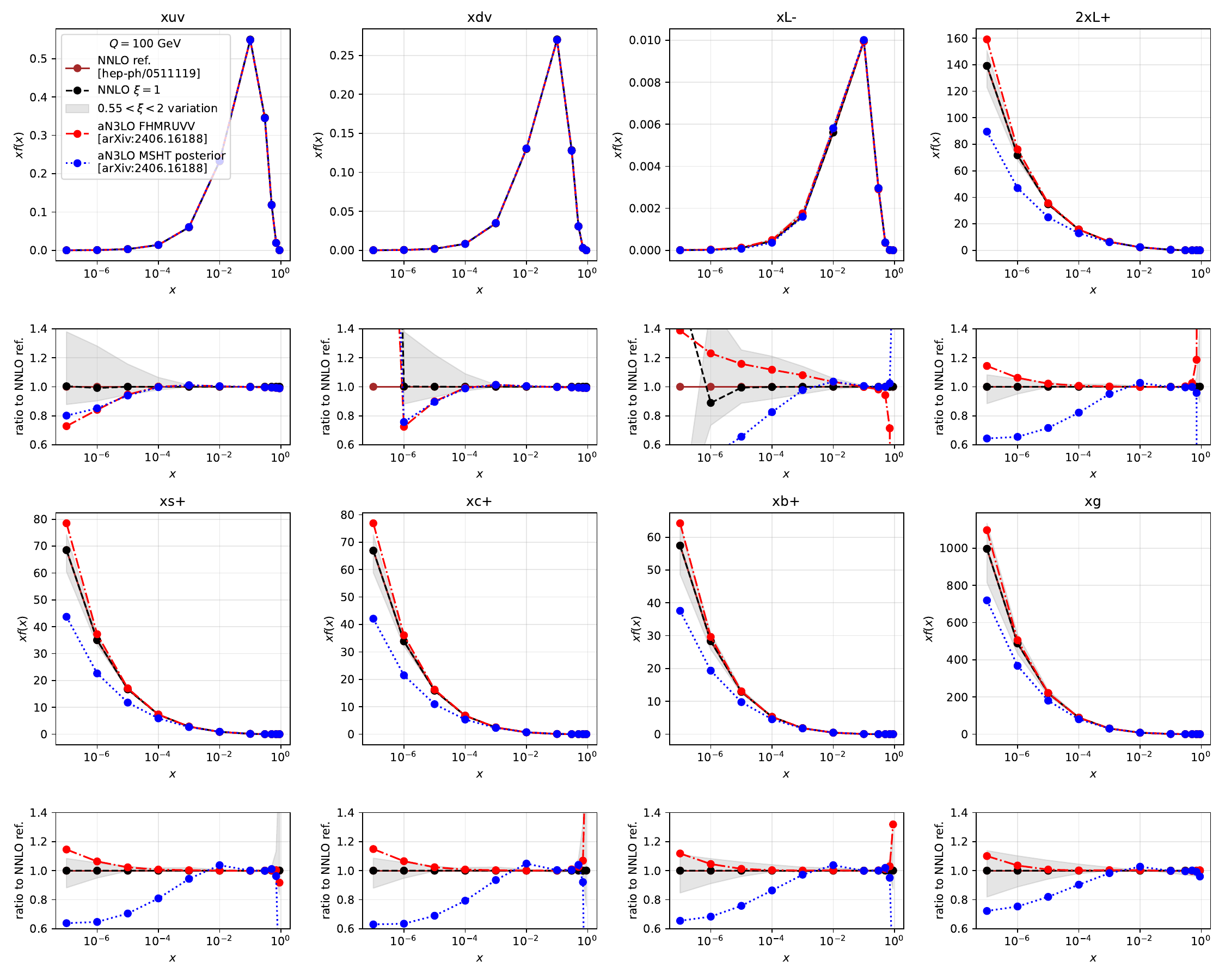}  
    \caption{Effects of the resummation scale $\xi$ on the NNLO DGLAP evolution 
    of PDFs, using the same initial distributions and settings as in the benchmarking 
    study~\protect\cite{Cooper-Sarkar:2024crx}. For comparison, two of the aN3LO 
    approximations from~\protect\cite{Cooper-Sarkar:2024crx}, MSHT-posterior and
    FHMRUVV, are also shown, as is the NNLO reference result from the 
     benchmarking exercise~\protect\cite{Dittmar:2005ed}.}
    \label{fig1-comparison}
\end{figure}

We now investigate perturbative systematic uncertainties in NNLO DGLAP 
evolution equations, based on the three-loop splitting  
functions~\cite{Moch:2004pa,Vogt:2004mw}, 
by using the technique of the $\xi$ resummation scale described in the previous 
section (see Eq.~(\ref{eq:andimscale})), 
as implemented in 
 {\tt APFEL++}~\cite{Bertone:2013vaa, Bertone:2017gds}. 
To do this, we employ the same set-up as in the benchmarking 
studies~\cite{Cooper-Sarkar:2024crx} and~\cite{Giele:2002hx,Dittmar:2005ed}, 
respectively at aN3LO and NNLO. That is, we take initial distributions 
at scale $Q_0^2 = 2$ GeV$^2$, given by  
input parameterisations~\cite{Cooper-Sarkar:2024crx}, and treat quark 
flavours by Variable Flavour Number scheme.  
We apply NNLO DGLAP evolution, by varying the $\xi$ resummation scale 
in a standard range around unity. In the PDF fit~\cite{Abdolmaleki:2026} 
with resummation scales, for instance, this range is taken to be  
$1/2 \leq \xi \leq 2$. In the present study, since the initial scale is  
2 GeV$^2$, and the code~\cite{Bertone:2013vaa, Bertone:2017gds} does 
not go below 0.75 GeV,   we take  the range $0.55 \leq \xi \leq 2$.
The $\xi = 1$ results from DGLAP evolution 
serve as a consistency check, and can be compared 
with the NNLO benchmark  from Ref.~\cite{Dittmar:2005ed}. 
The results from variations to $\xi = 2$ and $\xi = 0.55$ 
represent the uncertainty band from the perturbative 
DGLAP systematics beyond NNLO. 

Fig.~\ref{fig1-comparison} shows results for the $x$-dependence 
of PDFs evolved to $Q = 100$ GeV, where,   
following~\cite{Cooper-Sarkar:2024crx,Dittmar:2005ed}, 
we take linear combinations 
$q_v = q - {\overline q}$, $q_+ = q + {\overline q}$ for every flavour $q$, 
and $L_- = {\overline d} - {\overline u}$, $L_+ = 2 ( {\overline d} + {\overline u} )$. 
The $\xi = 1$ curves closely follow the NNLO result~\cite{Dittmar:2005ed}   in the
entire $x$ range, except for a few points at very low 
$ x < 10^{-5}$ and 
very high $ x > 0.7$  in regions where the corresponding distributions
vanish and cannot be accurately reproduced due to limited
numerical precision.    
The $\xi = 2$ and $\xi = 0.55$ curves provide uncertainty bands 
which are mostly small for moderate $x$ but, depending on 
the different flavor combinations, 
may become on the order of a few ten percent in the region 
 $x \ltap 10^{-3}$.  This region is 
 sensitive to singular contributions 
 for $x \to 0$ in the splitting functions, which affect 
 all orders in $\alpha_s$ at 
 leading-logarithmic~\cite{Kuraev:1976ge,Kuraev:1977fs,Balitsky:1978ic,Jaroszewicz:1982gr,Catani:1989sg,Ciafaloni:1987ur} and 
 next-to-leading-logarithmic~\cite{Catani:1994sq,Catani:1993rn,Catani:1993ww,Fadin:1998py,Ciafaloni:1998gs} level. 
 
 There exist different N3LO approximations, referred to as aN3LO, 
 which are studied and compared in detail in 
 Ref.~\cite{Cooper-Sarkar:2024crx}, and are based on the available 
four-loop results for splitting functions (see, e.g.,~\cite{Moch:2026fdf} for a 
recent overview). 
It is thus possible 
to compare aN3LO results with the results obtained from 
variations of the $\xi$ resummation scales. As examples, 
Fig.~\ref{fig1-comparison}  shows two such aN3LO curves, the 
so-called MSHT-posterior and  FHMRUVV approximations --- see 
Ref.~\cite{Cooper-Sarkar:2024crx}, and references therein, for  
the definition of these approximations and details on their construction. 
The two sets of curves behave differently in comparison with the 
resummation-scale variations: 
the FHMRUVV curves are, for  most of the $x$ kinematic 
range, either within the band defined by the $\xi$ variations 
or close to one or the other of the $\xi = 2$ and $\xi = 0.55$ curves;  
 the MSHT-posterior curves, on the other hand, are not,  and deviate 
from the $\xi$ variations,   for most of the flavour combinations, starting 
between $x \sim 10^{-2}$ and $x \sim 10^{-3}$.

\begin{figure}
    \centering 
    \includegraphics[width=1.0\linewidth]{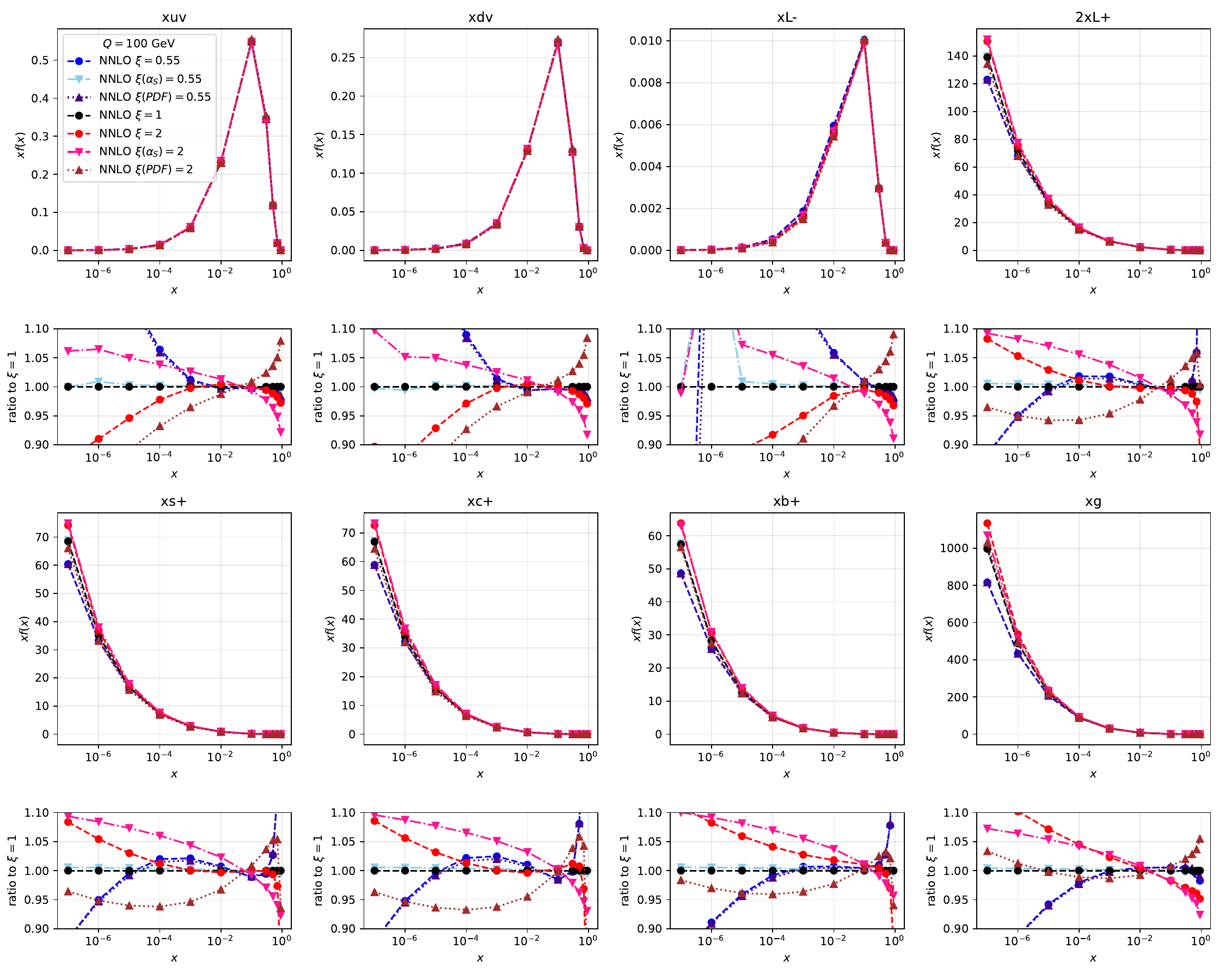}
    \caption{Decomposition of 
    the $\xi$ variations in Fig.~\ref{fig1-comparison} into 
    the contributions from $\alpha_s$ and PDF evolution.}
    \label{fig2-xi1xi2}
\end{figure}

The $\xi$ variations in the PDF $x$-dependence shown in 
Fig.~\ref{fig1-comparison} result 
from applying the resummation-scale method both to the evolution of 
the coupling $\alpha_s$ and to the evolution of PDFs. As discussed 
in~\cite{Bertone:2022sso,Bertone:2024snr}, it may be helpful to 
decompose the variations into the 
contributions from $\alpha_s$ and PDF evolution. The result of 
doing this decomposition is shown  in Fig.~\ref{fig2-xi1xi2}. 
We observe different behaviours from these  
contributions, depending on the value of the resummation scale $\xi$, 
on the different flavour combinations, on the region in $x$.  

For instance, for the $u$ and $d$ valence quarks, we see that 
with $\xi = 0.55$ the contribution from resummation-scale effects in 
the coupling evolution is 
strongly subdominant compared to the contribution from 
resummation-scale effects in PDF evolution, while with $\xi =  2$ 
the resummation-scale effects in the coupling and PDF evolutions 
have comparable size, opposite signs, and their 
signs also flip when going from low $x$ to high $x$. 
 For the gluon, on the other hand, the behaviour is similar to this 
 in the high-$x$ region, but quite different in the low-$x$ region.

\begin{figure}
    \centering 
    \includegraphics[width=1.0\linewidth]{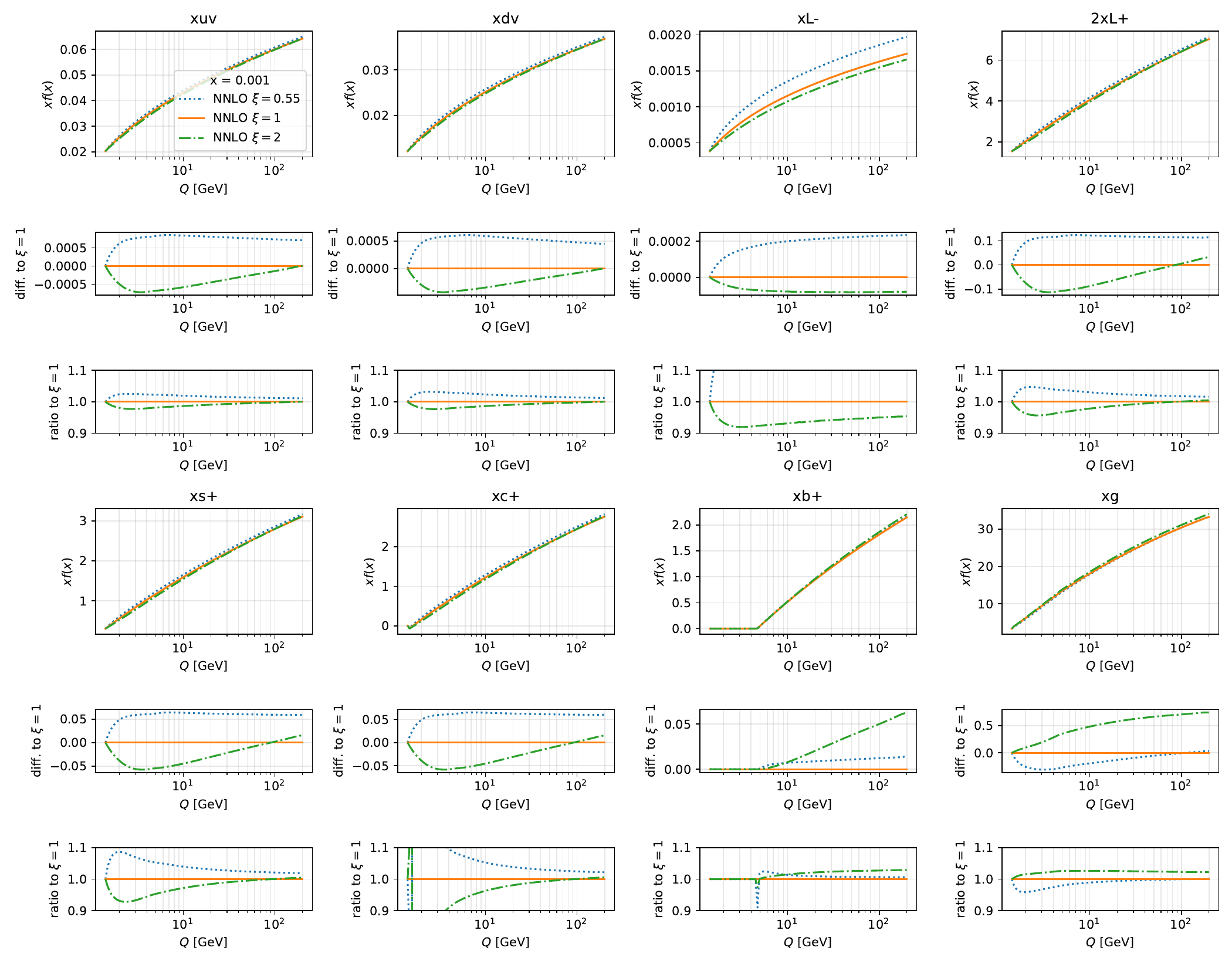}
    \caption{$Q$-dependence of the variations of the 
    resummation scale $\xi$ in NNLO DGLAP evolution, 
    for a fixed $x = 10^{-3}$, using the same initial distributions 
    and settings as in Fig.~\ref{fig1-comparison}.}
    \label{fig3-qdep}
\end{figure}

Resummation-scale uncertainties in DGLAP equations at 
three loops are shown  
in Figs.~\ref{fig1-comparison} and~\ref{fig2-xi1xi2} 
 for PDFs evolved to a fixed $Q$ value, $Q = 100$ GeV. 
Fig.~\ref{fig3-qdep} illustrates these effects with varying 
$Q$, showing $\xi$ variations for a fixed value of $x$.  
Resummation-scale effects arise along the whole interval spanned 
by the evolution, starting from zero at the initial scale and 
growing as the scale increases. Fig.~\ref{fig3-qdep} 
shows however that the detailed behaviour
varies depending on the value of the resummation scale and the 
flavour combination. For instance, the behaviours of 
the $\xi = 2$ and $\xi = 0.55$ curves are interchanged when going 
from $u$ and $d$ valence distributions to the gluon distribution.

\section{Conclusion}
\label{sec4}

In the era of precision physics at hadron colliders, given 
the high accuracy achieved by theoretical calculations, 
an important question is the evaluation of  
theoretical systematic uncertainties arising from 
the truncation of perturbative expansions. 
In this paper we have addressed this issue 
for the DGLAP equations, controlling the QCD evolution 
of PDFs. 

Working with NNLO DGLAP equations, i.e., three-loop splitting 
functions, we have 
 investigated the perturbative systematics from 
QCD corrections beyond three loops by 
using the method of variations of resummation scales. 
We have presented results for all partonic flavours,  as 
a function of $x$ and $Q^2$, from variations of the resummation scale 
parameter $\xi$ in the range around $\xi =1$  (0.55, 2), and 
examined separately the contributions of running  $\alpha_s$ and 
PDF splitting functions to the total systematics. 

We have performed a comparison 
with  different N3LO  approximations (aN3LO), 
obtained from the available partial results 
on four-loop splitting functions, which illustrates the 
kinematic regions, particularly at low $x$, in   which 
the perturbative systematic effects parameterised by  
the resummation scales are especially significant.



\begin{acknowledgments}
FH thanks the University of Hamburg and DESY for support 
and hospitality while part of this work was being done. 
SM acknowledges support by the European Research Council (ERC) with the ERC Advanced Grant 101095857, {\it Conformal-EIC}.
OZ acknowledges support from  
the MSCA4Ukraine Programme of the European Commission 
through the Alexander von Humboldt foundation. 
\end{acknowledgments}







\bibliography{bibl_hiprecDglap}

\end{document}